\documentclass[twocolumn,superscriptaddress,floatfix,aps,prx,10pt, longbibliography]{revtex4-2}
\usepackage[T1]{fontenc}
\usepackage[utf8]{inputenc}
\usepackage{amsmath,amsfonts,amssymb}
\usepackage{graphicx}
\usepackage{xcolor}
\usepackage{xr-hyper}
\usepackage[colorlinks=true, allcolors=blue]{hyperref}
\usepackage{braket}\usepackage{graphicx} 
\usepackage{lipsum}
\usepackage{comment}

\usepackage{nicematrix}
\usepackage{tikz}

\begin{document}
\title{Group-theoretical Hamiltonian framework for Q-factor scaling and classification of bound states in the continuum}
\author{Kristian Arjas}
\email{ARJASK@tcd.ie}
\author{Ortwin Hess}
\affiliation{School of Physcis and Rinn Quantum, Trinity College Dublin, The University of Dublin, Dublin 2, Ireland} 

\begin{abstract}
We reveal the unified origin behind previously distinct Q-factor scaling laws of bound states in the continuum.
By expressing the Hamiltonian in the symmetry-adapted basis, we find both structural asymmetry and in-plane momentum to generate off-diagonal couplings between irreducible representations.
From these emergent couplings, we derive the previously reported Q-factor scaling laws for structural symmetry and momentum perturbations, unifying and recontextualizing the underlying mechanisms as cross-couplings enabled by broken symmetries.
Additionally, the symmetry-adapted basis provides a natural distinction between symmetry-protected BICs and accidental BICs with the former being fully decoupled from, and the latter having zero projection on the irreducible representation compatible with escaping radiation.
Though motivated by photonics, the symmetry-based Hamiltonian framework is easily extended to other fields governed by mode-coupling, such as quantum systems and acoustics.
\end{abstract}

\maketitle

Bound states in the continuum (BICs) are peculiar eigenstates which remain localized despite having energy and momentum compatible with leaky modes \cite{hsu2016bound}.
As fundamentally a wave-phenomenon, BICs have been observed in a wide range of platforms, including electronic \cite{capasso1992observation}, acoustic \cite{lyapina2015bound}, with photonic BICs being of special interest due to their ease of fabrication and potential applications \cite{kang2023applications}.
Photonic BICs are typically realized either with photonic crystals \cite{plotnik2011experimental,lee2012observation, hsu2013observation,  ovcharenko2020bound, qin2023arbitrarily, zhang2023twisted, qin2024optical}, or plasmonic lattices.
In the electromagnetic far-field, BICs appear as dark states indicating decoupling from radiation continuum.
They are typically associated with a vortex of polarization affording BICs a high degree of topological protection \cite{zhen2014topological,zhang2018observation,doeleman2018experimental}, which makes them robust against perturbations and steerable in momentum space \cite{yoda2020generation,kang2021merging,hwang2021ultralow,jiang2023general}.
Recently, tailoring the z-dimension and breaking the out-of-plane symmetry has been shown to lead to novel BIC states, enabled by cross-coupling of the in-plane and out-of-plane modes\cite{yin2020observation,kuhner2023unlocking,liang2024local,kang2025janus,bi2026high}.

In systems of finite size, it is practically impossible, and often undesirable, to fully decouple BIC states from their environment.
The quasi-BICs (qBICs) inherit their symmetry-properties and disproportionally high, but finite, Q-factors from their theoretical counterpart \cite{asamoah2022finite}.
As creatures of momentum space, the BIC states exist as delocalized states in the structure, making them less sensitive to small imperfections in real-space.
The qBICs have found a wide range of applications from sensing \cite{kang2023applications}, nanoscale alignment \cite{zhang2026non}, beam manipulation \cite{kang2022coherent, bai2021terahertz, wang2020generating}, and lasing \cite{kodigala2017lasing,ren2022low,heilmann2022quasi,salerno2022loss,mohamed2022controlling,ren2022low,zhai2023multimode, arjas2024high,freire2025plasmonic, song2025high}, with the last two creating a strong link to the field of structured beams \cite{rosales2018review}.
The Q-factors of qBICs are typically controlled via two methods.
First is by deforming the structure, typically on the level of the unit-cell yielding $Q \propto \alpha^{-2}$-scaling with $\alpha$ being the asymmetry-factor \cite{koshelev2018asymmetric}, behavior that extends to out-of-plane perturbations as well \cite{kuhner2023unlocking}.
Second is the topological charge of the BIC $q$, which governs the confinement of the mode in momentum space with $Q\propto k^{-2|q|}$ \cite{jin2019topologically,kang2021merging,zhang2025perturbation}.
These laws have been separately established by looking at the far-field and expanding either the fields in open systems \cite{koshelev2018asymmetric}, far-field coefficients \cite{kang2021merging} or radiative resonant states \cite{zhang2025perturbation}.

In this work we show that these two scaling laws originate from the same underlying mechanism: emergent cross-couplings between BICs and radiative modes enabled by reduced symmetry.
This is done by rotating the system Hamiltonian to symmetry-adapted basis, a Hilbert-space derived from assumed spatial symmetries in the structure with group-theoretical methods.
Both $\alpha$ and $k$ enter the Hamiltonian as off-diagonal couplings, linking symmetry-protected BICs to modes compatible with escaping radiation.
We apply standard perturbation theory approach in the vicinity of the BIC to demonstrate the previously derived and separate Q-factor scaling laws, first for $\alpha$-scaling and then for momentum scaling.

The symmetry-adapted basis provides a natural distinction between symmetry-protected BICs and other, 'accidental' BICs.
We show the symmetry-protected BICs to be fully decoupled from irreducible representation (IR) compatible with escaping radiation, a feature that is evident from the Hamiltonian.
For accidental BICs, the cross-couplings between radiative and nonradiative IRs exist, however the existence of BICs can be inferred from the projections of the eigenvectors on the radiative IR.

\begin{figure}
    \centering
    \includegraphics[width=0.95\linewidth]{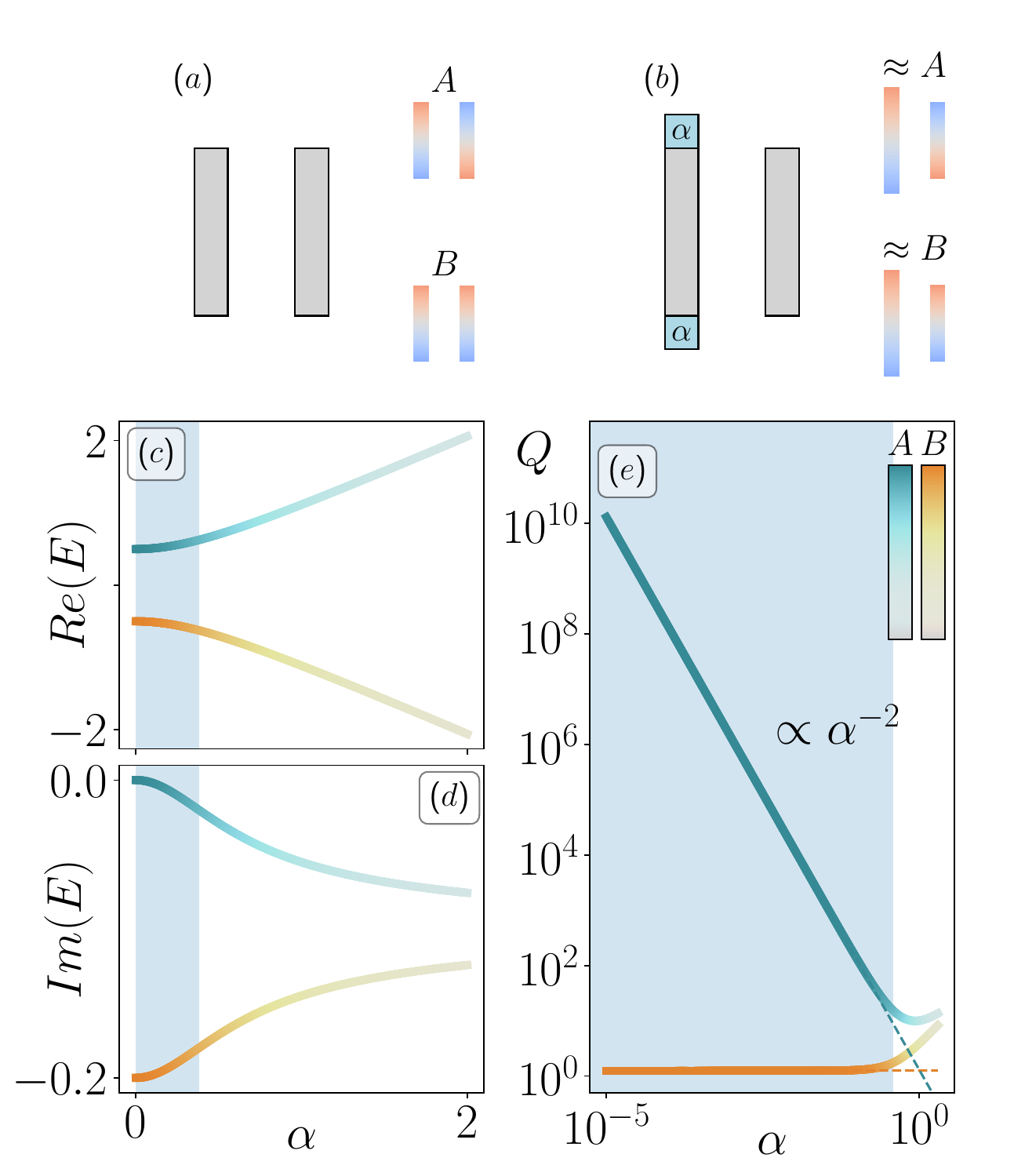}
    \caption{
        Coupling between modes enabled by the asymmetry factor.
        Examples of the unperturbed ($a$) and perturbed ($b$) structures with insets showing the two eigenmodes.
        In the symmetric case, the modes are fully rotationally symmetric ($A$) or antisymmetric ($B$).
        When perturbed, this condition is no longer exact.
        The real ($c$) and imaginary ($d$) energies of the modes as function of the asymmetry factor calculated with Eq. \ref{eq:asymm_eigs} $E_A = -E_B = 0.5$ and $\gamma_B = -0.2$.
        ($e$) The Q-factors of the modes shown in log-log-scale to demonstrate the $\alpha^{-2}$ dependency of the $A$-mode.
        The colors of the lines indicate the purity of the IR showing that the scaling-laws break down as the IR become sufficiently mixed.
        The shaded blue regions in the highlight the range or $\alpha$ where the scaling laws hold.
    }
    \label{fig:a_scaling}
\end{figure}

The unperturbed structures in \cite{koshelev2018asymmetric} are all $\mathbf{C}_{2}$ symmetric.
This group consists of two irreducible representations (IRs), one compatible with free-space radiation ($B$) and one incompatible ($A$).
Consequently the modes in $A$ are symmetry-protected BICs.
To illustrate the mechanism, let us consider a simple two-dimensional $\mathbf{C}_2$ symmetric Hamiltonian coupling the left- and right-propagating modes.
In this basis, the only nontrivial symmetry-operation ($C_2$ rotation) is performed by $\sigma_x$.
Due to the simplicity of the group, the unitary rotation to symmetry-adapted basis $U$ being constructed from eigenvectors of $\sigma_x$.
For general construction of $U$ refer to \cite{suppis, yuan2026group}.
We can express the Hamiltonian in symmetry-adapted-basis as
\begin{equation}
    \hat H = \begin{bmatrix}
        0 & t\\
        t & 0\\
    \end{bmatrix} \Rightarrow \hat H' = U^{-1}\hat H U 
    = \begin{bmatrix}
        t & 0\\
        0 & -t
    \end{bmatrix}
    \equiv\begin{bmatrix}
        E_A & 0\\
        0 & E_B
    \end{bmatrix},
    \label{eq:H2}
\end{equation}
where $t$ is the coupling strength, and $E_A$ and $E_B$ are the energies of $A$ and $B$ modes.
To express the broken symmetry, let us introduce the asymmetry-factor $\alpha$ as an off-diagonal coupling between the IRs.
The Hamiltonian has the well known eigenvalues $\lambda$
\begin{equation}
    \hat H = \begin{bmatrix} 
    E_A & \alpha\\
    \alpha^* & E_B
    \end{bmatrix}\Rightarrow
    \begin{cases}
    \lambda_A = E_A + \frac{1}{2}\sqrt{\Delta_E^2 + 4|\alpha|^2}\\
    \lambda_B = E_B + \frac{1}{2}\sqrt{\Delta_E^2 + 4|\alpha|^2}
    \end{cases}
    \label{eq:asymm_eigs}
\end{equation}
where $\Delta_E = E_A - E_B$.
To introduce losses in the system, we shall add a imaginary component to the energy of the radiative mode $E_B \rightarrow E_B - i\gamma_B$, similar to \cite{yuan2026group}.
The complex eigenenergies are shown in Fig \ref{fig:a_scaling}.
This is the effective-Hamiltonian equivalent to introducing a Lindbladian jump operator between the $B$-mode and radiation continuum \cite{suppis}.
The Q-factor scaling laws of the modes can be analytically derived for small perturbations by taking the second order Taylor approximation
\begin{align}
    \lambda_A(\alpha) &\approx E_A + \frac{2|\alpha|^2}{\Delta_E - i\gamma_B} + \mathcal{O}(\alpha^4) \nonumber \\ 
    \Rightarrow Q_A(\alpha) &= \frac{Re(\lambda_A(\alpha))}{2Im(\lambda_A(\alpha))} = \frac{C_1}{|\alpha|^2} + C_2, 
\end{align}
where $C_1$ and $C_2$ are constants with the full derivation in the Supplementary \cite{suppis}.
With a similar calculation, the $Q$-factor of the lossy mode can be shown to be roughly constant.
These scaling laws are depicted in Fig \ref{fig:a_scaling} ($c$).

In the electromagnetic far field BIC are associated with vortices of polarization, and are characterized by a topological charge, i.e., the winding number of the linear polarization components.
The charge enclosed within a counter-clockwise oriented contour $\mathcal{C}$ is evaluated as
\begin{equation*}
    q = \frac{1}{2}\oint_\mathcal{C} d\mathbf{k} \cdot \nabla \phi(\mathbf{k}),
\end{equation*}
with $\phi(\mathbf{k}) = \frac{1}{2}\arg(S_1(\mathbf{k}) + iS_2(\mathbf{k}))$ where $S_1$ and $S_2$ are the first two Stokes parameters.
The Q-factor scaling laws of photonic BICs are known to depend on $q$ as $Q(k) \propto k^{-2|q|}$, a connection which has been derived by performing Taylor expansions in the far-field \cite{jin2019topologically, kang2021merging}.
Here we provide a complementary perspective, where the scaling laws are explained by momentum generated cross-coupling terms in the Hamiltonian.

To understand how in-plane momentum breaks the symmetry-protection of a BIC, let us consider Hamiltonians similar to the ones studied in \cite{arjas2025topological}
\begin{equation}
    \hat H(\mathbf{k}) = \hat H_k(\mathbf{k}) + \hat H_c,
    \label{eq:H0}
\end{equation}
where $\hat H_k(\mathbf{k})$ contains all momentum dependent terms and $\hat H_c$ is a constant coupling Hamiltonian which lifts the degeneracy of the modes at high-symmetry points.
$\hat H_c$ is taken so that it does not break any symmetries, meaning it should appear as (block-)diagonal in the symmetry-adapted-basis.
This separation of the Hamiltonian is general and can be used in fields beyond photonics.
However, as we are mostly interested in photonic systems, let us take $\hat H_k(\mathbf{k})$ as the empty-lattice Hamiltonian describing uncoupled light in periodic medium
\begin{equation}
    \hat H_k(\mathbf{k}) = \frac{\hbar c}{n'}\sum_n |\mathbf{\Gamma}_n - \mathbf{k}| \ket{\psi_n}\bra{\psi_n},
    \label{eq:Hk}
\end{equation}
where $n$ sums the relevant Diffracted Orders (DOs), and $n'$ is refractive index of the background medium, here set as 1.
In the basis of DOs this Hamiltonian is diagonal, even for finite $\mathbf{k}$.
If we rotate $\hat H_k(\mathbf{k})$ to the symmetry-basis it becomes apparent that $\mathbf{k}$ breaks the symmetry, as $\hat H'_k(\mathbf{k})$ is no longer (block-)diagonal.

This is best demonstrated by with a perturbative approach.
For this purpose, let us take a Taylor expansion of $\hat H(\mathbf{k})$ around $\mathbf{k} = 0$
\begin{align*}
    \hat H(\mathbf{k}) = \hat H_c + T_0(\mathbf{k}) +  \sum_{m \geq 1}T_m(\mathbf{k}),
\end{align*}
where $T_m(\mathbf{k})$ is the $m$th expansion term.
Calculating $T_1(\mathbf{k})$ with $|\mathbf{\Gamma_n} - \mathbf{k}| = \sqrt{\Gamma^2 - 2\Gamma k \cos(\theta_n) + k^2}$, where $\Gamma = |\mathbf{\Gamma_n}|$ and $k = \mathbf{|k|}$, we find
\begin{equation}
    \frac{T_1(\mathbf{k})}{\hbar c} = \sum_n k\frac{\partial}{\partial_k} \hat H_k(0)= -2k\sum_n\cos(\theta_n) \ket{\psi_n}\bra{\psi_n},
    \label{eq:T1_first}
\end{equation}
where $\theta_n$ is the angle between the $n$:th DO and $\mathbf{k}$.

Rotational eigenstates in $N$-fold rotationally symmetric systems are generally of the form \cite{carlon2019optically}
\begin{equation}
    \ket{\psi_j} = \sum_n e^{ijn\alpha} \ket{\psi_n},
    \label{eq:psi}
\end{equation}
where $\alpha = 2\pi/N$, with states $\ket{\psi_n}$ oriented counter-clockwise, and $j$ acting as momentum-space analogue to (total) angular momentum.
$j$ is directly connected to the character of the smallest rotation $\chi^{IR} = e^{ij\alpha}$, and thus $\ket{\psi_j}$ are the basis-vectors of the symmetry-adapted basis.
The characters $\chi^{IR}$ can be further linked to the phase windings of left- and right-handed components of the field \cite{salerno2022loss}
\begin{align}
    q_{\mp}^{IR} &= \pm1 - \frac{N}{2\pi}\arg{\chi^{IR}_{\mp}} + (m'\cdot N),
    \label{eq:qir}
\end{align}
allowing for making the connection $q_{\mp}^{IR} = \pm 1 -j_\mp$ with $m' = 0$ for convenience.
If reflectional symmetries are present, $j_- = -j_+$ \cite{vaikkari}.
In Eq. \ref{eq:qir}, the $\pm1$ term corresponds to the spin of the field-component, with the half-charges $q_\pm$ being connected to the topological charge of the BIC as $q = (q_- - q_+)/2$ \cite{yoda2020generation}.
The following derivation holds for both field components, with the only difference being the $j$ corresponding to the topologically trivial mode $q_\mp = 0$.

We can relate the angles $\theta_n$ and $\alpha$ in Eq. \ref{eq:T1_first} and \ref{eq:psi} as $\theta_n = n\alpha + \theta_0$, yielding 
\begin{align}
    \frac{T_1(\mathbf{k})}{\hbar c} \ket{\psi_{j}} &= -k\sum_n\underbrace{(e^{i(\theta_0 + n\alpha)} + e^{-i(\theta_0 + n\alpha)})}_{=2\cos(\theta_n)}e^{ijn\alpha}\ket{\psi_n} \nonumber\\
    = -k &\sum_n\left(e^{i\theta_0}e^{i(j+1)n\alpha}  + e^{-i\theta_0}e^{i(j-1)n\alpha}\right)\ket{\psi_n} \nonumber\\
    = -k&\left(e^{i\theta_0}\ket{\psi_{j+1}} + e^{-i\theta_0}\ket{\psi_{j-1}} \right). \label{eq:T1} 
\end{align}
Thus we find $T_1(\mathbf{k})$ to provide couplings between $\ket{\psi_{j}}$ and $\ket{\psi_{j\pm 1}}$, and thus between modes with topological charges differing by one.

Repeating the calculation for $T_2(\mathbf{k})$ yields
\begin{equation}
    \frac{T_2(0)}{\hbar c}\ket{\psi_j} = \frac{k^2}{8\Gamma}\left(2\ket{\psi_j} - e^{i\theta_0}\ket{\psi_{j + 2}} - e^{-i\theta_0}\ket{\psi_{j-2}} \right), \label{eq:T2}
\end{equation}
showing that the parabolic term, in addition to energy correction term, provides coupling from $j$ to $j\pm 2$ linking modes that have topological charges differing by two.
In fact, it can be shown that $T_m(0)$ will result in coupling between $j$ and $j\pm m$, in addition to corrections to earlier couplings.
As the origin of this scaling is the cosine term originating form the dot product, the derivation is easily applicable to systems beyond photonics.

To evaluate the Q-factor scaling laws, let us consider a standard textbook perturbation theory approach \cite{perturbation}.
For this purpose, let us take the Hamiltonian at $\Gamma$ as the base $\hat H_0 = \hat H_c + T_0(0)$, and take all $k$-dependent terms as the perturbation $\hat H'= \sum_{m\geq1} T_m(0)$.
As before, we make the trivial mode ($q_\mp = 0$) lossy by adding an imaginary component to $\hat H_c$.
Note that the perturbation $\hat H'$ is still Hermitian, allowing us to ignore the first-order correction $E^{(1)} = \braket{\psi|\hat H'|\psi}$ as it is real and does not introduce any imaginary components to any modes.
The second order correction is important, as it mixes the energies of different eigenstates introducing loss to the BIC states.
\begin{align*}
    &E^{(2)}_j = \sum_{j'\neq j} \frac{|\braket{\psi_{j'}|\hat H'|\psi_j}|^2}{E_{j'} - E_j}\\
    &= \sum_{j' \neq j} \frac{|\braket{\psi_{j'} | T_1(0) + T_2(0) + ... | \psi_j}|^2}{E_{j'} - E_j }.
\end{align*}
The expression is drastically simplified by evaluating the inner products with Eqs. \ref{eq:T1} and \ref{eq:T2}, applying the orthogonality of states $\braket{\psi_{j'}|\psi_j} = \delta(j',j)$, and $\delta(j + m_1,j)\delta(j + m_2,j) = \delta(m_1,m_2)$.
The resulting expansion is of the form
\begin{align}
    \frac{E^{(2)}_j}{(\hbar c)^2} &= k^2\left(\Delta E_{j+1}^{-1} +\Delta E_{j-1}^{-1} \right) \nonumber \\
    &+\frac{k^4}{64\Gamma^2}\left(\Delta E_{j+2}^{-1} + \Delta E_{j-2}^{-1} \right)     \label{eq:2nd_o_corr}\\
    &+\frac{k^6}{256\Gamma^4}\left(\Delta E_{j+3}^{-1}+ \cdots + \Delta E^{-1}_{j-3}\right)  + \mathcal{O}(k^8)\nonumber ,
\end{align}
where $\Delta E_{j\pm m} = E_{j\pm m} - E_j$.
While the energies $E_{j+m}$ and $E_{j-m}$ might be different, these are only constants.
For our purposes, the primary result is that both $j\pm m$ are proportional to same power of $k$.

At this point, it is worth refocusing on our objective: to establish the scaling laws of Q-factors of modes with different topological charges.
The system contains only one lossy mode, which is the topologically trivial one.
The second order corrections to the energies allow the imaginary component of the lossy mode to mix with the BIC modes via the $\Delta E_{j\pm m}$ terms in expansion \ref{eq:2nd_o_corr}.
As per Eq. \ref{eq:qir}, the differences in $j$ are equal but opposite to differences in $q$.
From Eq. \ref{eq:2nd_o_corr} we can see the leading terms with $j\pm 1$, i.e. $|\Delta q| = 1$, to be proportional $k^2$, the terms with $j \pm 2$ to $k^4$ and so on.
As there is assumed to be only one lossy mode at $q = 0$, the induced imaginary components to modes $q\pm m$ are proportional to $k^{2|q|}$.
As the BIC mode with $|q|$ has no other sources of loss, by the symmetry of the couplings, 
\begin{equation*}
    Q_q(k) = \frac{Re(E_q)}{2Im(E_q)} \propto k^{-2|q|}.
\end{equation*}

\begin{figure*}
    \centering
    \includegraphics[width=\linewidth]{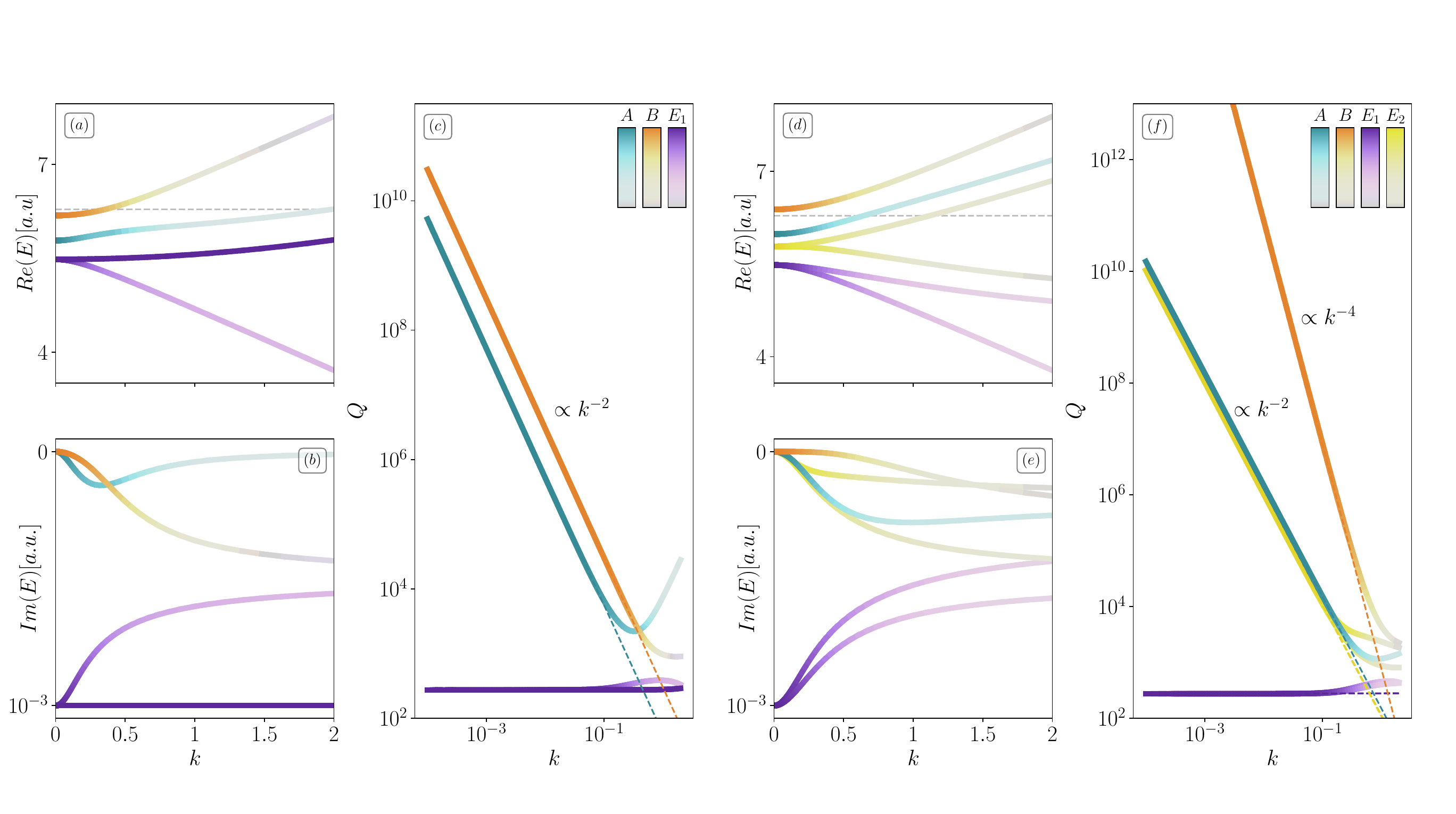}
    \caption{
        The real $(a)$ and imaginary $(b)$ energies of a $C_{4v}$-symmetric system described by eq. \ref{eq:H0} with perturbative terms introduced to lift degeneracies and make IR $E$ lossy.
        The Q-factors of the modes $(c)$ of $A$- and $B$-modes can be seen to fall off as $Q\propto |\mathbf{k}|^{-2}$ while the $Q$-factor of $E$-modes remain roughly constant confirming the known scaling laws $Q \propto |\mathbf{k}|^{-2|q|}$.
        $(d-f)$ same but for a $C_{6v}$-symmetric structure.
        The $B$-mode of $C_{6v}$ can be seen to drop off as $Q\propto|\mathbf{k}|^{-4}$, as it hosts a BIC with charge $q = -2$ at $\Gamma$.
        These scaling laws can be seen to hold roughly as long as the IRs remain pure indicating region where perturbation theory is applicable.
    }
    \label{fig:kscaling}
\end{figure*}

As concrete examples, let us consider $\mathbf{C}_4$- and $\mathbf{C}_6$ symmetric structures.
Both of these have Hamiltonians as described by Eqs. \ref{eq:H0} and \ref{eq:Hk}.
In both cases, we have introduced the constant coupling matrix $\hat H_c$ to lift the degeneracy at $k = 0$ and to introduce losses in the topologically trivial modes ($E_1$).
The imaginary and real dispersions are shown in Fig. \ref{fig:kscaling} ($a$-$b$) and ($d$-$e$) with the Quality-factors calculated in ($c$) and ($f$).
As can be seen, the Q-factors follow the expected scaling law of $Q \propto k^{-2|q|}$.

The symmetry-basis provides a natural distinction between symmetry-protected BIC and other, also known as 'accidental' BICs.
As mentioned before, radiation propagating in free-space belongs to a single IR ($B$ in $\mathbf{C}_2$, $E_1$ for higher rotational symmetries).
When moving from near-field to far-field, the symmetry-properties of the modes are not altered.
Thus only the component of the eigenvector compatible with free-space radiation, i.e, topologically trivial modes, is allowed to leak.

Symmetry-protected BICs can be identified \textit{a priori} by identifying the IR of the eigenmode.
In presence of symmetries, the Hamiltonian is block-diagonal in symmetry-adapted basis and hence, BIC states remain fully decoupled from any radiative channels, which are all contained in the block associated with the topologically trivial modes.
The IR of any specific mode is easily verified by calculating its projection in the symmetry-adapted basis
\begin{equation*}
    |\alpha_{IR}|^2 = \braket{\psi_i|P_{IR}|\psi_i} = \delta_{i,IR},
\end{equation*}
where $P_{IR}$ are the projection matrices derived from spatial symmetries and $i$ denotes the IR of the state $\ket{\psi_i}$.
Furthermore, if the basis and symmetry-operators can be defined, the number of symmetry-protected BIC states can be calculated with the IR decomposition.
For mathematical details, see \cite{inui2012group,suppis}.

Accidental BICs exist at finite $\mathbf{k}$ where, as demonstrated earlier, the Hamiltonian is no longer block-diagonal.
It should be noted, that in some cases it is possible the off-diagonal components from symmetry-perturbations and in-plane momentum to cancel at specific $\mathbf{k}$ decoupling the BIC modes from radiative channels.
Generally, the accidental BIC can be expected to be coupled to the leaky modes in some manner.

In this case, the existence of a BIC can be inferred by calculating the magnitude of the projection of the eigenvector to the radiative IR.
With the projection matrices derived from the symmetry-operations of the structure, this condition for BIC reads as 
\begin{equation*}
    |\alpha_{\gamma}|^2 = \braket{\psi|P_{\gamma}|\psi} = \braket{\psi|\psi_{\gamma}}\braket{\psi_{\gamma}|\psi} = 0,
\end{equation*}
where $\gamma$ denotes the radiative IR ($B$ in $\mathbf{C}_2$, $E_1$ in higher rotational symmetries).

To demonstrate this, let us consider a $\mathbf{C}_{6v}$-symmetric (vector) system which hosts a symmetry-protected BIC with topological charge $q = -2$ in its $B$-IRs.
To generate off-diagonal BICs, we introduce a symmetry-perturbation term to $\hat H_c$ between the $A_1$ and $B_1$ IRs.
\begin{equation}
    \hat H_c \rightarrow \hat H_c + \alpha \ket{\psi_{B_1}}\bra{\psi_{A_1}} + \alpha^*\ket{\psi_{A_1}}\bra{\psi_{B_1}}.
\end{equation}
Note that this preserves the $\mathbf{C}_{3v}$ symmetry entailed in $\mathbf{C}_{6v}$, as $A_1$ and $B_1$ of $\mathbf{C}_{6v}$ both belong to $A_1$ of $\mathbf{C}_{3v}$ \cite{overvig2020selection}.

\begin{figure*}
    \centering
    \includegraphics[width=0.95\linewidth]{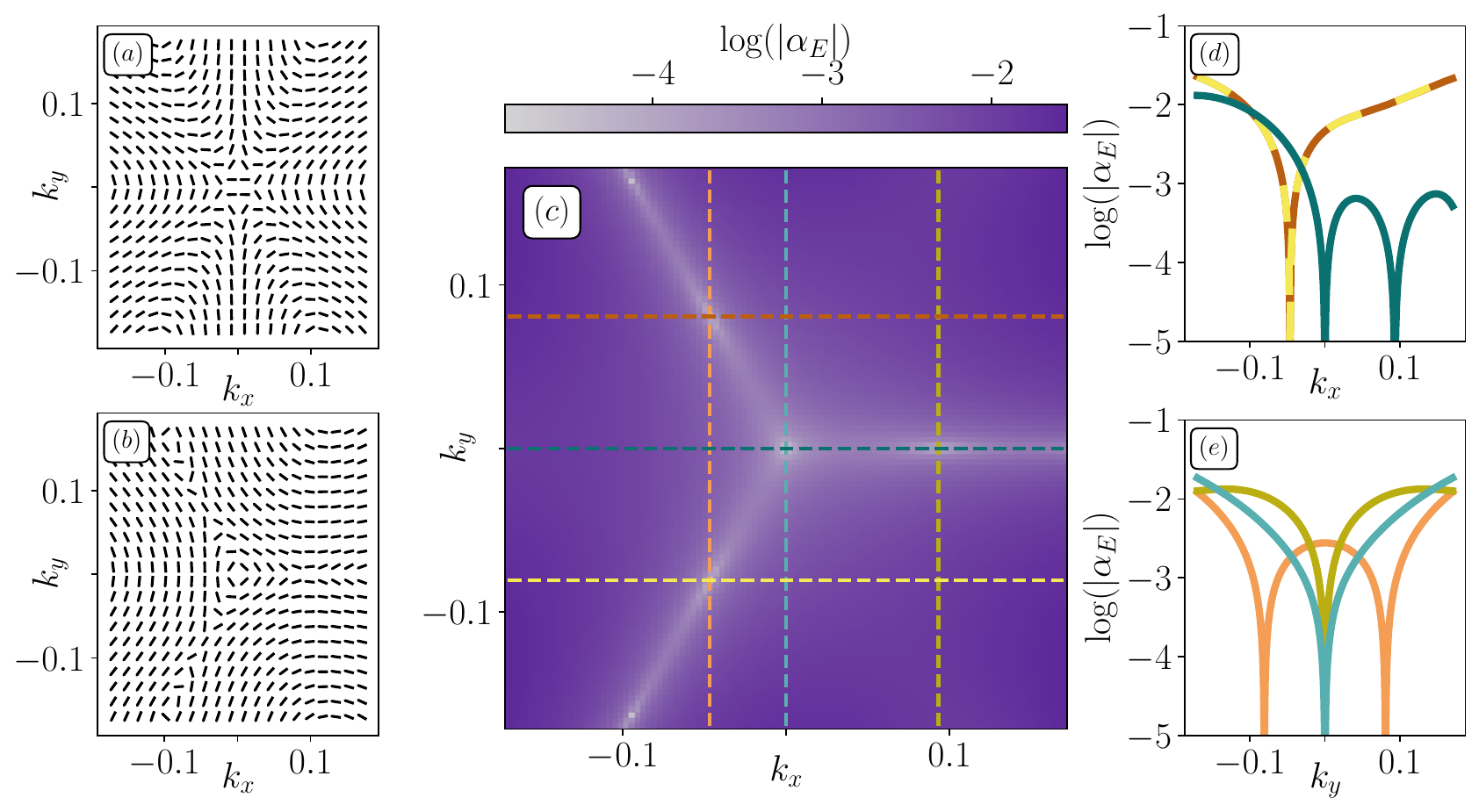}
    \caption{
    The unperturbed $(a)$ and perturbed $(b)$ far-field polarizations from the band hosting $B_2$ IR in the unperturbed case.
    The far-field is calculated as a coherent sum of the near-field modes.
    The unperturbed case shows a polarization vortex with $q = -2$ in the center, with the perturbation lifting the topological protection transforming the charge in the center into $q = +1$ and generating three $q = -1$ charges in a charge-conserving manner.
    $(c)$ shows the magnitude of the near-field eigenvector projected to the $E$ IR in logarithmic scale.
    $(d)$ and $(e)$ show cuts along $k_x$ and $k_y$ intersecting the singularities showing that $|\alpha_E|$ drops to zero.
    }
    \label{fig:projection}
\end{figure*}

Fig \ref{fig:projection} shows the unperturbed ($a$) and perturbed ($b$) far-fields of the mode associated with $B_1$ in $\mathbf{C}_{6v}$, with the unperturbed polarization map clearly displaying the $q = -2$ symmetry-protected BIC at the center.
When perturbed, the topological charge is seen to split in three charges of $q = -1$, moving away from $\Gamma$ at angles of $2\pi/3$, with one charge of $q = +1$ remaining at the origin in accordance with charge conservation and the remaining $\mathbf{C}_{3v}$-symmetry.

Fig. \ref{fig:projection} ($c$) shows the magnitude eigenvector projected on the radiative IR ($E_1$) with cross-cuts along $k_x$ and $k_y$ shown in ($d$) and ($e$) respectively.
As can be seen, the projection drops to zero at all momenta associated with a BIC, not only at $\Gamma$ where the mode is fully decoupled from radiative IR.
It then follows, that at accidental BIC the mode, while potentially remaining coupled to radiative channels, stays orthogonal to the radiative modes.

To illustrate the difference, it is useful to consider an analogous system of masses and springs, with one mass being damped.
The symmetry-protected BICs are fully decoupled from the radiative modes, which would correspond to springs missing between undampened and dampened masses.
For accidental BICs, all masses are expected to be connected, but the modes are such where the dampened masses remain stationary, and thus, the mode remains lossless.


It should be noted BICs can exists even when $|\alpha_E| \neq 0$, as the IR $E$ can contain modes that still remain decoupled from the environment.
However, when $|\alpha_E| = 0$ the mode is a BIC as it lacks the component capable of coupling to far-field.
Calculating the projections allows us to identify accidental BICs, but not necessarily all of them.
Due to orthogonality, modes with zero projection to radiative modes have no losses and thus are known to be BICs.
However, it is possible for the IR compatible with radiation to contain non-radiative modes.
Usually this happens if the symmetry under consideration is not high enough.
For example, the $E$ IR of $\mathbf{C}_3$ contains both the radiative ($E_{1}$) and nonradiative IR ($E_{2}$) of $\mathbf{C}_6$.
Further, the trivial symmetry $\mathbf{C}_1$ has only one IR which contains all modes, whether they are BICs or not.

In this letter we have explored the techniques originating from mathematical group theory.
Defining the relevant symmetry-operators allows us to construct a set of IR-projection matrices opening the door to the symmetry-adapted-basis, which provides an intuitive perspective to well-known properties of BICs.
This allows us to recontextualize the origin of the BIC Q-factor scaling laws with emergent couplings between IRs, providing physical intuition for the mechanism.

The symmetry-basis allows us to express the difference between symmetry-protected BIC and accidental BIC.
In the symmetry-basis, the symmetry-protected BIC are fully decoupled from the bright modes.
Conversely, the Hamiltonian containing accidental BIC is no longer block-diagonal in the symmetry-basis.
Still, the eigenstates remain orthogonal to the radiative states, a feature that is easily verified with the relevant projection matrices.

\begin{acknowledgments}
We thank Grazia Salerno for fruitful discussions. This publication has emanated from research conducted with the financial support of Research Ireland, under Grants MetaQuant (18/RP/6236), QuantVortex (RI GOIPD/2026/3139) and 23/RC/12197 at Rinn Quantum.
\end{acknowledgments}

\bibliography{lib}

\appendix
\section{Supplementary}

\subsection{Primer on group-theory}

Here we provide a brief primer on group theory in context of physics.
For more thorough look, please refer to \cite{inui2012group}.

Symmetry-group is a set of symmetry-operations $\mathcal{G} \in \{g_0, g_1, g_2,....\}$.
When Hamiltonian is said to be $\mathcal{G}$-symmetric, it means that the Hamiltonian commutes with all symmetry-operators in the group
\begin{equation}
    [\hat H, D(g)] = 0 \quad \forall \quad g \in \mathcal{G},
    \label{eq:comm}
\end{equation}
where $D(g)$ is the representation matrix of (abstract) symmetry-operation $g$ with the form of $D(g)$ depending on the basis that is chosen.

Here we will focus on spatial symmetry-groups, which consist of rotations around $z$-axis, in- and out-of-plane reflections, and combinations of the three.
The groups considered in this work are the n-fold rotationally symmetric group $\mathbf{C}_n = \{E, C_n,C_n^2, C_n^3,... \}$ consisting of rotations of identity $E$ and rotations of $j\cdot 2\pi/n$, and $\mathbf{C}_{nv}$ which also includes in-plane reflections, i.e., $\sigma_v : x \rightarrow -x$.
While similar, $\mathbf{C}_{nv}$ have some doubly-degenerate irreducible representations (IR) while $\mathbf{C}_n$ does not.
This is easy to understand in terms of angular momentum.
If reflections are present, the system cannot tell the difference between positive and negative angular momentum, leading to two states with equal energy.
The logic is the same for symmetry-groups, albeit a bit more abstract.

After deciding the basis, the number of modes, and their symmetry characteristics, can be directly derived from the representation matrices, i.e., matrix versions of the symmetry operators present.
The IR-decomposition is calculated as 
\begin{equation}
    n_{IR} = \frac{h_{IR}}{g}\sum_{i \in \mathcal{G}} \chi_i^{IR} \text{Tr}(D(g_i)),
    \label{eq:ir_decomp}
\end{equation}
where $h_{IR}$ is the dimension of the IR (1 for singlets, 2 for doublets), $i$ sums over symmetry-operations in the group, $\chi_i^{IR}$ are the (Irreducible) characters from the relevant character tables, and $g$ is the size of the group i.e. the number of symmetry-operations.
Note that this calculation does not involve the Hamiltonian at all.
Due to the commutation relations in Eq. \ref{eq:comm}, the Hamiltonian will have $n_{IR}$ eigenmodes with their symmetry-properties dictated by the relevant IR.

Second useful technique is the construction of projection matrices $P_{IR}$
\begin{equation}
    P_{IR} = \ket{\psi_{IR}} \bra{\psi_{IR}} = \frac{h_{IR}}{g}\sum_{i \in \mathcal{G}} \chi_i^{IR} D(g_i),
    \label{eq:proj_matrix}
\end{equation}
where $\ket{\psi_{IR}}$ is the set of eigenvectors with similar symmetry-characteristics.

These projection matrices allow us to project states and operators in the relevant symmetry subspaces.
The magnitude of vector projection of state $\ket{\psi}$ to IR subspace is found as  
\begin{equation*}
    \bra{\psi}P_{IR}\ket{\psi} = \underbrace{\braket{\psi|\psi_{IR}}}_{\alpha^*_{IR}} \underbrace{\braket{\psi_{IR}|\psi}}_{\alpha_{IR}} =|\alpha_{IR}|^2.
\end{equation*}

The projection matrices allow us to extract the components of operators that act on modes with certain symmetry-properties
\begin{equation*}
    P_{IR}\hat O = \hat O_{IR}.
\end{equation*}

\subsubsection{Derivation of unitary matrix for symmetry transformation}

In this work, the results were achieved by rotating the Hamiltonian to the symmetry-adapted basis.
The rotation is achieved with a unitary rotation $U$
\begin{equation*}
    \hat H' = U^{-1} \hat H U,
\end{equation*}
with the basis-vectors of $\hat H'$ being $\ket{\psi_{IR}}$.
Due to potential mismatch in the number of IR and dimensions of $\hat H$, $\hat H'$ is going to be block-diagonal, where the size of each block is given by the number of IR with similar symmetry characteristics, i.e., $n_{IR}$.

The content of each block is found as 
\begin{equation}
    \hat H'_{i,j} = \bra{\psi_i}\hat H \ket{\psi_j}.
\end{equation}
This can be connected to projection matrices via 
\begin{equation}
    \ket{\psi_i}\hat H'_{i,j}\bra{\psi_j} = P_{i} \hat H P_j.
    \label{eq:PHP}
\end{equation}
To extract the block corresponding to $i,j$, let us apply eigendecomposition $A = Q\Lambda Q^{-1}$ on the projection matrices
\begin{equation}
    P_i \hat H P_j = Q_i\Lambda_iQ_i^{-1} \hat H Q_j \Lambda_jQ_j^{-1},
\end{equation}
where $\Lambda$ is a diagonal matrix containing eigenvalues, which for a projection matrix are either 1 or 0, and $Q$ being the matrix containing all eigenvectors.
Now, multiplying Eq. \ref{eq:PHP} from the left with $Q_{i}^{-1}$ and with $Q_j$ from the right
\begin{equation}
    Q_i^{-1} \ket{\psi_i} \hat H_{i,j}' \bra{\psi_j}Q_j = \tilde \Lambda_i \hat H_{i,j}' \tilde \Lambda_j^T = \Lambda_i Q^{-1}_i \hat H Q_j \Lambda_j,
    \label{eq:rot}
\end{equation}
where $\tilde \Lambda = Q^{-1}\ket{\psi}, \tilde \Lambda^T = \bra{\psi}Q$ are column and row vectors of ones and zeros picking out the block.
On the right-hand-side, $\Lambda Q^{-1}$ is a matrix where only eigenvectors with nonzero eigenvalues are preserved.

As we want to rotate the full matrix $\hat H$ to the symmetry-adapted basis, we need to consider all IR present, so that $\hat H'$ and $\hat H$ have same dimensions.
From Eq. \ref{eq:rot} we can construct the unitary rotation $U$ as a matrix containing all eigenvectors of different projection matrices
\begin{equation}
    U = \sum_j Q_j \Lambda_j = \Big[\ket{\psi_{{A_1}}}, \ket{\psi_{{A_2}}}, \ket{\psi_{{E_1}}}...\Big],
    \label{eq:U}
\end{equation}
with $j$ summing over all IR.
As the matrix contains (normalized) eigenvectors, the inverse is simply the complex conjugate $\hat U^{-1} = U^\dagger$.

\subsection{Explicit forms of \textit{U}}

In Eq. \ref{eq:H2}, we are considering a $\mathbf{C}_2$-symmetric Hamiltonian is transformed to s
This is derived from the representation matrices of symmetry-operations of $\mathbf{C}_2 = \{E, C_2\}$ acting on our basis
\begin{equation*}
    D(E) = \begin{bmatrix}
        1 & 0\\
        0 & 1
    \end{bmatrix}, \quad
    D(C_2) = \begin{bmatrix}
        0 & 1\\
        1 & 0
    \end{bmatrix}.
\end{equation*}

The system has the projection matrices, calculated with Eq. \ref{eq:proj_matrix} with character table of $\mathbf{C}_2$
\begin{equation*}
    P_A = \frac{1}{2}\begin{bmatrix}
        1 & 1\\
        1 & 1
    \end{bmatrix}, \quad 
    P_B = \frac{1}{2}\begin{bmatrix}
        1 & -1\\
        -1 & 1
    \end{bmatrix}.
\end{equation*}
From the (normalized) eigenvectors of $P_A$ and $P_B$ with eigenvalues 1, we find

\begin{equation*}
    U_{\mathbf{C}_2} = \frac{1}{\sqrt{2}}\begin{bmatrix}
        1 & 1\\
        1 & -1
    \end{bmatrix}.
\end{equation*}

The $\mathbf{C}_{4v}$-symmetric Hamiltonian in the basis of four diffracted orders, oriented counter-clockwise has the following representation matrices
\begin{align*}
    D(E) &= \begin{bmatrix}
        1 & 0 & 0 & 0\\
        0 & 1 & 0 & 0\\
        0 & 0 & 1 & 0\\
        0 & 0 & 0 & 1
    \end{bmatrix}, \quad
    D(C_4) = \begin{bmatrix}
        0 & 1 & 0 & 0\\
        0 & 0 & 1 & 0\\
        0 & 0 & 0 & 1\\
        1 & 0 & 0 & 0
    \end{bmatrix}, \\
    D(C_2) &= \begin{bmatrix}
        0 & 0 & 1 & 0\\
        0 & 0 & 0 & 1\\
        1 & 0 & 0 & 0\\
        0 & 1 & 0 & 0
    \end{bmatrix}, \quad
    D(C_4^3) = \begin{bmatrix}
        0 & 0 & 0 & 1\\
        1 & 0 & 0 & 0\\
        0 & 1 & 0 & 0\\
        0 & 0 & 1 & 0
    \end{bmatrix}, \\
    D(\sigma_x) &= \begin{bmatrix}
        0 & 0 & 1 & 0\\
        0 & 1 & 0 & 0\\
        1 & 0 & 0 & 0\\
        0 & 0 & 0 & 1
    \end{bmatrix}, \quad
    D(\sigma_y) = \begin{bmatrix}
        1 & 0 & 0 & 0\\
        0 & 0 & 0 & 1\\
        0 & 0 & 1 & 0\\
        0 & 1 & 0 & 0
    \end{bmatrix}, \\
    D(\sigma_d) &= \begin{bmatrix}
        0 & 0 & 0 & 1\\
        0 & 0 & 1 & 0\\
        0 & 1 & 0 & 0\\
        1 & 0 & 0 & 0
    \end{bmatrix}, \quad
    D(\sigma_d') = \begin{bmatrix}
        0 & 1 & 0 & 0\\
        1 & 0 & 0 & 0\\
        0 & 0 & 0 & 1\\
        0 & 0 & 1 & 0
    \end{bmatrix}.
\end{align*}
With Eq. \ref{eq:proj_matrix}, the (non-zero) projection matrices
\begin{align*}
    P_{A_1} &= \frac{1}{4}\begin{bmatrix}
        1 & 1 & 1 & 1\\
        1 & 1 & 1 & 1\\
        1 & 1 & 1 & 1\\
        1 & 1 & 1 & 1
    \end{bmatrix}, 
    P_{B_2} = \frac{1}{4}\begin{bmatrix}
        1 & -1 & 1 & -1\\
        -1 & 1 & -1 & 1\\
        1 & -1 & 1 & -1\\
        -1 & 1 & -1 & 1
    \end{bmatrix}, \\
    P_{E} &= \frac{1}{2}\begin{bmatrix}
        1 & 0 & -1 & 0\\
        0 & 1 & 0 & -1\\
        -1 & 0 & 1 & 0\\
        0 & -1 & 0 & 1
    \end{bmatrix}. \\
\end{align*}

The unitary rotation is derived from the eigenvectors of projection matrices is
\begin{equation}
    U_{\mathbf{C}_{4v}} = \frac{1}{2}\begin{bmatrix}
        1 & -\sqrt{2} & 0 & -1\\
        1 & 0 & -\sqrt{2} & 1 \\
        1 & \sqrt{2} & 0 & -1\\
        1 & 0 & \sqrt{2} & 1
    \end{bmatrix}.
\end{equation}

Analogously, for $\mathbf{C}_{6_v}$-symmetric structure
\begin{equation}
    U_{\mathbf{C}_{6v}} = \frac{1}{6}\begin{bmatrix}
        \sqrt{6} & -3 & 3 & -3 & -3 & -\sqrt{6}\\
        \sqrt{6} & -3 & 0 & 3 & 0 & \sqrt{6}\\
        \sqrt{6} & 0 & -3 & 0 & 3 & -\sqrt{6}\\
        \sqrt{6} & 3 & -3 & -3 & -3& \sqrt{6}\\
        \sqrt{6} & 3 & 0 & 3 & 0& -\sqrt{6}\\
        \sqrt{6} & 0 & 3 & 0 & 3& \sqrt{6}\\
    \end{bmatrix}
\end{equation}

\subsection{Derivation of radiative loss in symmetry-basis in $\mathbf{C}_2$}

\label{ch:rad_symm_loss}

Let us consider a simple $\mathbf{C}_2$-symmetric system with left- and right-propagating modes ($\ket{\psi_-}, \ket{\psi_+}$).
Additionally, let us expand the system to include a radiation continuum $\ket{c}$ as third state, giving us the basis $\ket{\psi} = [\ket{\psi_+}, \ket{\psi_-}, \ket{c}]^T$.
Defining the relevant $\mathbf{C}_2$ symmetry operators
\begin{equation*}
    D(E) = \begin{bmatrix}
        1 & 0 & 0\\
        0 & 1 & 0\\
        0 & 0 & 1
    \end{bmatrix}, D(C_2) =\begin{bmatrix}
        0 & 1 & 0\\
        1 & 0 & 0\\
        0 & 0 & 1
    \end{bmatrix}, 
\end{equation*}
allows us to build projection matrices using equation \ref{eq:proj_matrix}
\begin{equation}
    P_A = \frac{1}{2}\begin{bmatrix}
        1 & 1 & 0\\
        1 & 1 & 0\\
        0 & 0 & 2
    \end{bmatrix},
    P_B = \frac{1}{2}\begin{bmatrix}
        1 & -1 & 0 \\
        -1 & 1 & 0\\
        0 & 0 & 0
    \end{bmatrix}.
\end{equation}

With the method described in previous section, we obtain the unitary rotations with equation \ref{eq:U} as 
\begin{equation}
    U = \frac{1}{2}\begin{bmatrix}
        \sqrt{2} & 0 & -\sqrt{2}\\
        \sqrt{2} & 0 & \sqrt{2}\\
        0 & 1 & 0
    \end{bmatrix}.
\end{equation}

We now have means of moving between the light-cone basis and symmetry-basis $\ket{\psi'} = [\ket{\psi_A}, \ket{c},\ket{\psi_B}]$.
Note, that continuum in this case continuum is compatible with IR $A$ as we take it to be symmetric with rotation $C_2$.
Alternatively, we could have taken it to be antisymmetric, slightly altering the form of the following jump-operator, but not the end result.
To introduce loss, let us introduce a jump-operator from bright mode ($\ket{\psi_B}$) to continuum
\begin{equation*}
    L_B' = \sqrt{\gamma_B} \begin{bmatrix}
        0 & 0 & 0\\
        0 & 0 & 1\\
        0 & 0 & 0
    \end{bmatrix} \Rightarrow (L_B')^\dagger L_B = \gamma_B\begin{bmatrix}
        0 & 0 & 0\\
        0 & 0 & 0\\
        0 & 0 & 1
    \end{bmatrix}.
\end{equation*}
Rotating this back to light-cone basis
\begin{equation}
    L^\dagger_BL_B = U(L'_B)^\dagger L'_B U^{-1} = \gamma_B\begin{bmatrix}
        1 & -1 & 0\\
        -1 & 1 & 0\\
        0 & 0 & 0
    \end{bmatrix} = 2\gamma_BP_B.
\end{equation}
Focusing on the system allows us to construct the common effective Hamiltonian
\begin{equation}
    \hat H_{eff} = \hat H + i\frac{\gamma_B}{4}\begin{bmatrix}
        1 & -1\\
        -1 & 1
    \end{bmatrix},
\end{equation}

with the loss-terms originating from jump-operators from the bright mode to the continuum.

\subsection{Quality-factor scaling of eigenmodes}
\label{ch:Q-factor-scaling}
Starting with the Taylor expansion for $\lambda_A$
\begin{equation}
    \lambda_A(\alpha) = E_A + \frac{2\alpha^2}{E_A - (E_B - i\Gamma_B)}
    = E_A + \frac{2\alpha^2}{\Delta + i\Gamma_B},
\end{equation}
where $\Delta = E_A - E_B$.
For the calculation of $Q_A$, we need to split the real and imaginary parts
\begin{equation}
    \Rightarrow E_A + 2\alpha^2\frac{\Delta - i\Gamma_B}{\Delta^2 - \Gamma_B^2}
    = E_A + 2\alpha^2 \frac{\Delta}{\Delta^2 - \Gamma_B^2} - \frac{2i\alpha^2\Gamma_B}{\Delta^2 - \Gamma_B^2}.
\end{equation}
Now, the Q-factor
\begin{align*}
    Q_A = \left|\frac{Re(\lambda_A)}{2Im(\lambda_A)}\right| = 
    \frac{E_A + 2\alpha^2\frac{\Delta}{\Delta^2 - \Gamma_B^2}}{2\frac{2\alpha^2\Gamma_B}{\Delta^2 - \Gamma_B^2}}\\
    = \frac{E_A(\Delta^2 - \Gamma_B^2)}{4\Gamma_B \alpha^2}
    + \frac{\Delta}{\Gamma_B},
\end{align*}
where we find the constants $C_1 = E_A(\Delta^2 - \Gamma_B^2)/4\Gamma_B$ and $C_2 = \Delta/\Gamma_B$.
For small $\alpha$, the first term dominates, except when $\Delta = \Gamma_B$, which corresponds to an Exceptional Point.

Repeating the calculation for $\lambda_B$, we find

\begin{align*}
    \lambda_B(\alpha) &\approx E_B - i\Gamma_B - \frac{2\alpha^2}{\Delta + i\Gamma_B}\\
    &= E_B - i\Gamma_B - 2\alpha^2\frac{\Delta - i\Gamma_B}{\Delta^2 - \Gamma_B^2}.
\end{align*}

Taking the Quality-factor
\begin{align*}
    Q_B &= \frac{E_B - \frac{2\alpha^2\Delta}{\Delta^2 - \Gamma_B^2}}
    {2\left(\Gamma_B - \frac{2\alpha^2 \Gamma_B}{\Delta^2 - \Gamma_B^2}\right)}
    = \frac{E_B(\Delta^2 - \Gamma_B^2) - 2\alpha^2 \Delta}{2\Gamma_B (\Delta^2 - \Gamma_B^2) - 4\alpha^2\Gamma_B}\\
    &\approx \frac{E_B}{2\Gamma_B},
\end{align*}
when $\alpha$ is small.

\subsection{Character tables of relevant symmetry-groups}

\begin{table}[!ht]
    \centering
    \begin{tabular}{c||c|c|c|c}
         $\mathbf{C}_4$ & $E$ & $C_4$ & $C_2$ & $C_4^3$ \\
         \hline
         $A$    & $1$ & $1$ & $1$ & $1$\\
         $B$ & $1$ & $-1$ & $1$ & $-1$\\
         $E^{(1)}$ & $1$ & $i$ & $-1$ & $-i$\\
         $E^{(2)}$ & $1$ & $-i$ & $-1$ & $i$
    \end{tabular}
    \hspace{0.5cm}
        \begin{tabular}{c||c|c|c|c|c}
         $\mathbf{C}_{4v}$ & $E$ & $2C_4$ & $C_2$ & $2\sigma_v$ & $2\sigma_d$ \\
         \hline
         $A_1$ & $1$ & $1$ & $1$ & $1$ & $1$\\
         $A_2$ & $1$ & $1$ & $1$ & $-1$ & $-1$\\
         $B_1$ & $1$ & $-1$ & $1$ & $-1$ & $1$\\
         $B_2$ & $1$ & $-1$ & $1$ & $1$ & $-1$\\
         $E$   & $2$ & $0$ & $-2$ & $0$ & $0$\\ 
    \end{tabular}
    \caption{Character tables of $\mathbf{C}_4$ and $\mathbf{C}_{4v}$}
    \label{tab:placeholder}
\end{table}

\begin{table}[!ht]
    \centering
    \begin{tabular}{c||c|c}
         $\mathbf{C}_2$ & $E$ & $C_2$  \\
         \hline
         $A$    & $1$ & $1$\\
         $B$ & $1$ & $-1$ \\
    \end{tabular}
    \hspace{0.1cm}
        \begin{tabular}{c||c|c|c|c|c|c|}
         $\mathbf{C}_{6v}$ & $E$ & $2C_6$ & $2C_3$ & $C_2$ & $2\sigma_v$ & $2\sigma_d$ \\
         \hline
         $A_1$ & $1$ & $1$ & $1$ & $1$ & $1$ & $1$\\
         $A_2$ & $1$ & $1$ & $1$ & $1$ & $-1$ & $-1$\\
         $B_1$ & $1$ & $-1$ & $1$ & $-1$ & $-1$ & $1$\\
         $B_2$ & $1$ & $-1$ &$1$ & $-1$ & $1$ & $-1$\\
         $E_1$ & $2$ & $1$ & $-1$ & $-2$ & $0$ & $0$\\ 
         $E_2$ & $2$ & $-1$ & $-1$ & $2$ & $0$ & $0$\\ 
    \end{tabular}
    \caption{Character tables of $\mathbf{C}_{2}$ and $\mathbf{C}_{6v}$}
    \label{tab:placeholder}
\end{table}
\subsection{Connection between coupling scaling law}

Let us consider a general $N$-fold rotationally symmetric system with $\hat H(\mathbf{k}) = \sum_i^N (|\mathbf{\Gamma}_i - \mathbf{k}|) \cdot \ket{\psi_i}\bra{\psi_i}$, where $\mathbf{\Gamma}_i$ are diffracted orders arranged in an $N$-fold rotationally symmetric manner.
For $N = 4$ and $N = 6$ this results in a Hamiltonian investigated in the main paper.
The goal is to evaluate the order of the first direct coupling between IR in symmetry-basis.
As the unitary transformation is independent of $k$, the derivatives are simply rotated in our symmetry-basis
\begin{equation}
    \frac{\partial^N}{(\partial k)^N}\hat H'(\mathbf{k}) = U^{-1} \frac{\partial^N}{(\partial k)^N} \hat H(\mathbf{k})U.
\end{equation}

To find the derivatives, let us first evaluate the terms as
\begin{equation*}
    |\mathbf{\Gamma}_i - \mathbf{k}| = (\Gamma^2 - 2\cos(\theta)k\Gamma  + k^2)^{1/2},
\end{equation*}
with $\theta$ being the angle of our derivative and DO $i$.
Due to symmetry, the magnitude of all $\mathbf{\Gamma}_i = \Gamma$.
It is straightforward to find the derivatives with the chain rule as
\begin{align*}
    h(k) &= f(g(k))\\ \Rightarrow h' &= g'f'(g)\\
    h'' &= g''f'(g) + (g')^2f''(g)\\
    h'''&= g'''f'(g) + 3g'g''f''(g) + (g')^3f'''(g)\\
    \vdots
\end{align*}
with the dependence on $k$ being implicit.
With $f(x) = x^{1/2}$ and $g(k) = \Gamma^2 - 2\cos(\theta)k\Gamma + k^2$, we can find the derivatives
\begin{align*}
    g' &= -2\cos(\theta)\Gamma + 2k,\quad    g''= 2, \quad g''' = 0.
\end{align*}
As we are interested in Taylor expansion around $k = 0$, the forms of the functions are simplified quite drastically.
\begin{align*}
    h(0) &= \sqrt{\Gamma^2} = \Gamma,\\
    h'(0) &= \frac{-2\cos(\theta)\Gamma}{2\Gamma} = -\cos(\theta),\\
    h''(0)&= 2\cdot \frac{1}{2\Gamma} + (-2\cos(\theta)\Gamma)^2\left(\frac{-1}{4\Gamma^3}\right)\\
    &= \frac{1}{\Gamma}(1 - \cos^2(\theta)) = \frac{\sin^2(\theta)}{2\Gamma},\\
    h'''(0) &= 0 + 3(-2\cos(\theta)\Gamma)\cdot 2\cdot \frac{-1}{4\Gamma^3}\\
     & \qquad + (-2\cos(\theta)\Gamma)^3\frac{3}{8\Gamma^5}\\
    &= \frac{3}{\Gamma^2}(\cos(\theta) - \cos^3(\theta)).
\end{align*}

The reason for going into details in this form is to explicitly state the $\cos^n(\theta)$-term for the $n$th derivative, as the angle $\theta$ is inherently connected to the rotational symmetries, and thus to the properties of the modes.
For simplicity, let us consider only $\mathbf{C}_n$ symmetric structure.
The symmetry places the following condition on the eigenvectors
\begin{equation*}
    R\left(\frac{2\pi}{N}\right)\ket{\psi} = \chi_{IR}^*\ket{\psi},
\end{equation*}
where $\chi_{IR}$ is the character corresponding to a rotation of $2\pi/N$.
The complex conjugate of $\chi_{IR}$ is used as character tables define rotations clockwise.
In our light-cone basis where the DOs are ordered counter-clockwise, this immediately yields us the symmetric eigenvectors in the lightcone basis as
\begin{align*}
    \ket{\psi_j} &= \sum_ne^{ijn\alpha}\ket{\psi_n},\\
\end{align*}
where $\alpha = 2\pi/N$ and $j$ corresponds to a specific IR, and acts in an analogous manner to angular momentum.
From this formalism it is evident that rotating sample by $2\pi/N$ counter-clockwise, i.e., taking ($n \rightarrow n+1$) introduces a phase shift of $\chi_{IR} = e^{ij\alpha}$.
We are now in position for calculating cross-coupligns between IR.
From the derivatives established earlier, we can calculate the linear component of the Taylor expansion $T_1(0)$ as 
\begin{align*}
    T_1(0) &= k\cdot \frac{\partial \hat H}{dk}\Big |_{k=0} = k\cdot h'(0) = -k\cos(\theta).
\end{align*}
Calculating the effect of this on a rotational eigenstate $\ket{\psi_j}$
\begin{align*}
    T_1(0)\ket{\psi_j} &= k\sum_n -\cos(\theta_n) e^{ijn\alpha}\ket{\psi_n}\\
    &= -\frac{k}{2}\sum_n (e^{in\theta} + e^{-in\theta})e^{ijn\alpha}\ket{\psi_n}\\
    &= -\frac{k}{2}\sum_n (e^{in(j\alpha + \theta)} + e^{in(j\alpha - \theta)})\ket{\psi_n}.
\end{align*}
Rewriting the angle $\theta = \alpha + \theta_0$, we find the first derivative of the Hamiltonian has the following effect
\begin{equation*}
    T_1(0)\ket{\psi_j} = -\frac{k}{2}\left(e^{i\theta_0}\ket{\psi_{j+1}} + e^{-i\theta_0}\ket{\psi_{j-1}}\right).
\end{equation*}
Thus, we find the first derivative to provide couplings between modes with $j$ to $j\pm 1$.

Similarly, evaluating the effect of the second derivative

\begin{align*}
    T_2(0) = &\frac{1}{2}k^2\cdot h''(0) = \frac{k^2}{2\Gamma} \sin^2{\theta} = \frac{k^2}{4\Gamma}(1 - \cos(2\theta))\\ 
\Rightarrow     T_2(0)\ket{\psi_j} &= \frac{k^2}{8\Gamma}\sum_n\left(2 - e^{2in\theta} - e^{-2in\theta}\right)e^{ijn\alpha} \ket{\psi_n}\\
&= \frac{k^2}{8\Gamma}\left(2\ket{\psi_j} - e^{i\theta_0}\ket{\psi_{j+2}} - e^{-i\theta_0}\ket{\psi_{j-2}} \right),
\end{align*}
thus providing direct coupling between $\ket{\psi_j}$ and $\ket{\psi_{j\pm2}}$ (and self-coupling).

If one continues to evaluate higher and higher terms of the Taylor expansion, it quickly becomes apparent, that each term will introduce a coupling from $\ket{\psi_j}$ to $\ket{\psi_{j\pm m}}$, where $m$ is the order of the Taylor component.
This originates from the last component of the chain rule, which always introduces a $(g')$-term with each derivative, which leads to a $\cos^m(\theta)$-term in $T_m(0)$.
When expanded, the $\cos^m(\theta) = (e^{i\theta} + e^{-i\theta})^m$ will contain terms of $e^{\pm im\theta}$.

\end{document}